\documentclass{article}
\usepackage[dblblindworkshop, final]{neurips_2026}
\workshoptitle{TAE (Trust-AI-Eval): Can We Trust AI Evaluation?}
\usepackage[utf8]{inputenc}
\usepackage[T1]{fontenc}
\usepackage[hidelinks,hypertexnames=false]{hyperref}
\usepackage{url}
\usepackage{booktabs}
\usepackage{amsmath,amssymb}
\usepackage{graphicx}
\usepackage{float}
\usepackage{placeins}
\usepackage{microtype}
\newcommand{\compatfig}[3]{\includegraphics[width=#2]{#1}}
\newcommand{\compatfigalt}[4]{\IfFileExists{#1}{\includegraphics[width=#3]{#1}}{\includegraphics[width=#3]{#2}}}
\title{Beyond Global Shuffles: Auditing the Construct Validity of Clinical Measurement--Text Pairing Evaluations}
\author{%
Yaser Kord \\
Freiburg Center for Data Analysis,\\
Modeling and AI (FDMAI)\\
University of Freiburg, Freiburg, Germany\\
\texttt{yaser.kord@fdm.uni-freiburg.de}
\And
Moritz Hess \\
Institute of Medical Biometry and Statistics\\
Faculty of Medicine and Medical Center\\
University of Freiburg, Freiburg, Germany\\
\texttt{moritz.hess@uniklinik-freiburg.de}
\And
Jens Timmer \\
Institute of Physics\\
Faculty of Mathematics and Physics\\
University of Freiburg, Freiburg, Germany\\
\texttt{jeti@fdm.uni-freiburg.de}%
}
\begin{document}
\maketitle

\begin{abstract}
A true-pair versus shuffled-pair comparison is a natural way to ask whether cross-modal correspondence
matters, but a global shuffle changes more than encounter identity. We audit what inference such a control
supports using first-12-hour measurements and prospectively available clinical notes from MIMIC-III
($n{=}24{,}887$; mortality $10.4\%$). Note reassignment is treated as an evaluation intervention, with
one-to-one derangements that preserve progressively more observed pre-landmark context. Under VICReg,
the true-pair contrast falls from $+0.158$ AUROC against global shuffling to $+0.024$ under coarse context
matching and is unresolved under the strongest control (strict timing: $+0.0024$, $95\%$ CI
$[-0.0085,+0.0164]$). Under one frozen symmetric InfoNCE specification, the strict strongest-control
contrast remains $+0.0207$ ($[+0.0062,+0.0301]$), with a paired objective interaction of $+0.0183$
($[+0.0015,+0.0290]$). Masking a patient's original counterpart when it would otherwise act as an explicit
in-batch negative produces essentially no change. At fixed review budgets of $5\%$, $10\%$, and $20\%$,
the InfoNCE contrast corresponds to $0.98$, $1.75$, and $2.64$ additional mortality events detected per
$1{,}000$ screened. Global shuffling is therefore a useful gross-mismatch stress test but can markedly
overstate evidence for encounter-specific pairing utility. The negative-control construction and alignment
objective jointly determine what this evaluation can support.
\end{abstract}

\section{Introduction}
Evaluation protocols are part of the scientific claim they are used to support. A perturbation may be
precisely implemented yet still change several relevant factors at once, so the resulting performance
contrast need not isolate the construct named in the interpretation. This issue is especially important in
high-stakes multimodal settings, where ``mismatch'' can conflate identity with clinical context,
documentation patterns, and care-setting structure.

Clinical notes and structured measurements provide a concrete test case. Prior clinical multimodal work
has shown that notes can improve prediction and that multimodal pretraining can be useful when outcome
labels are scarce~\citep{husmann2022notes,king2023measurementnote,baldenweg2024contrastive}, and that
fusion design matters for other clinical modality pairs~\citep{hayat2022medfuse}.
Those findings do not by themselves establish that the \emph{identity of the paired encounter} contributes
additional downstream utility. A true-pair versus global-shuffle comparison seems to test that claim, but
global shuffling simultaneously disrupts EHR era, ICU unit, admission type, physiology, missingness,
documentation characteristics, and encounter identity. Better performance on true pairs therefore shows
sensitivity to gross cross-modal mismatch; it does not isolate encounter identity.

For a utility measure $U$, we distinguish
\[
\begin{aligned}
V_{\mathrm{text}}&=U(\mathrm{text})-U(\mathrm{measurements}),\\
V_{\mathrm{fusion}}&=U(\mathrm{fusion})-\max\{U(\mathrm{text}),U(\mathrm{measurements})\},\\
V_{\mathrm{pair}}(C)&=U(T)-U(C).
\end{aligned}
\]
where $T$ is the true measurement--note assignment and $C$ is an incorrect-pair control. The third
estimand is the focus of this audit. We treat note reassignment as an \emph{evaluation intervention} and
construct one-to-one derangements that preserve progressively more pre-landmark context. The design is
analogous in spirit to conditional perturbation methods that preserve dependence on measured covariates
rather than breaking it wholesale~\citep{berrett2020conditional,candes2018knockoffs}.

The alignment objective is also part of the intervention. Under a non-contrastive objective, changing the
assignment changes the designated positive correspondence. Under an explicit-negative objective such as
InfoNCE~\citep{oord2018cpc}, it also changes which examples enter the negative set. The pairing contrast
obtained from a fixed observed-context control therefore need not be invariant across objectives.

The paper does not propose a new representation-learning architecture. It audits what a commonly used
pairing evaluation can support. We construct a progressive negative-control ladder; repeat the strongest
comparison under strict prospective note timing; compare VICReg with one frozen symmetric InfoNCE
specification; test one concrete false-negative explanation by masking the original counterpart when it
would otherwise appear as an in-batch negative; and translate the strongest-control contrast into fixed
review-budget quantities. Prespecified heterogeneity, temporal, representation, preprocessing, and
secondary-outcome checks are retained as stress tests rather than independent confirmations.
\section{Evaluation protocol, data, and methods}
\textbf{Cohort and temporal availability.}
We use MIMIC-III~\citep{johnson2016mimic}, distributed through PhysioNet~\citep{goldberger2000physionet},
and retain the first ICU stay of adults aged 18--89. Eligibility requires
the patient to be alive and still in the ICU at a 12-hour landmark, and the endpoint is admission-level
\texttt{HOSPITAL\_EXPIRE\_FLAG}. The strict prospective-timing cohort requires both charting and storage
to occur no later than ICU admission plus 12 hours. We exclude discharge summaries, retrospective
addenda, and notes lacking a reliable prospective availability time. This leaves $24{,}887$ patients,
with $17{,}585$ in training and $7{,}302$ in test, including $2{,}595$ deaths. Train and test splits are
patient-disjoint.

Two related cohorts appear in the analysis. The corrected-feature cohort ($n{=}25{,}153$) supports the
legacy VICReg control ladder and the authoritative InfoNCE corroboration. The strict prospective-timing
cohort ($n{=}24{,}887$; $17{,}585$/$7{,}302$; $2{,}595$ deaths) is used for the primary objective
comparison. We do not interpret differences between these cohorts as causal timing effects because cohort
composition, note representation, and assignment count also change.

Structured inputs are summaries of 11 selected vital-sign and laboratory variables over hours 0--12.
Missingness indicators are available to the matching procedure and baseline analyses, but they are not
inputs to the VICReg measurement encoder. Notes are transformed with TF--IDF followed by
64-dimensional truncated SVD~\citep{deerwester1990lsa}. Each cohort has its own transform, fitted only
on that cohort's training notes. Measurement-only, text-only, and concatenated fusion baselines are
evaluated with fixed kNN ($k{=}15$) and gradient boosting. Full-data contrasts use paired patient
bootstrap intervals. The modality analysis contains 30 nested label trajectories, whereas the pairing
audit uses 20 frozen labelled subsets at each budget (Appendix~\ref{sec:modality}).

\textbf{Paired pretraining, mismatch controls, and alignment objectives.}
VICReg~\citep{bardes2022vicreg} trains separate measurement and note encoders from outcome-unlabelled
pairs. Across $T$, $G$, $R$, $C_{\mathrm{current}}$, and $C_{\mathrm{strong}}$, we hold fixed the neural
architecture, optimizer, frozen-representation construction, $L_2$-regularized logistic head, labelled
subsets, and test patients. The only experimental change is the measurement--note assignment used during
pretraining. Thus the pairing arms are interventions on the pretraining correspondence within one fixed
pipeline rather than different model classes.

The primary low-label summary is the arithmetic mean AUROC over
$n\in\{50,100,250,500,1000\}$. A derangement is a one-to-one reassignment for which no patient keeps
their own note. The ladder contains true pairs $T$, a global derangement $G$, an EHR-era-matched
derangement $R$, a coarse context control $C_{\mathrm{current}}$, and a stronger context control
$C_{\mathrm{strong}}$. Both clinical controls keep pairs within the same EHR era $\times$ ICU unit
$\times$ admission-type stratum. The coarse control additionally uses local proximity on measurement
PC1. The strong control matches on 26 pre-landmark dimensions spanning measurement summaries,
missingness, age, sex, note count, and note length, and minimizes a shrinkage-Mahalanobis cost through
exact one-to-one derangements inside context-local blocks. Matching cannot use self-pairs, repeated note
recipients, train--test crossings, outcomes, predicted risk, lexical or semantic text features, or
post-landmark information (Appendix~\ref{sec:matching}).

For the objective-sensitivity analysis, the architecture, input representation, split, assignments,
random seeds, labelled subsets, training schedule, frozen classifier, and evaluation protocol are kept
unchanged. Only the alignment objective differs. The InfoNCE model uses $L_2$-normalized encoder outputs
and symmetric in-batch InfoNCE~\citep{oord2018cpc} in the normalized cross-modal form used by
CLIP~\citep{radford2021clip}, with temperature $0.10$, Adam at learning rate
$10^{-3}$, batch size $1024$, $400$ epochs, deterministic fp32 CPU execution, and the final epoch as the
checkpoint. No projector is added, and no hyperparameter is selected against test outcomes. Derangement
remains confined to pretraining (Appendix~\ref{sec:infonce}).

We also evaluate whether the InfoNCE residual could be explained by a specific false-negative mechanism.
Whenever a deranged example's original counterpart appears in the batch, that single non-positive logit
is removed from both denominators while leaving the assigned positive and every other negative intact.
The same operation is verified to be a no-op for the true-pair arm (Appendix~\ref{sec:mask}).

\begin{figure}[!t]
\centering
\compatfig{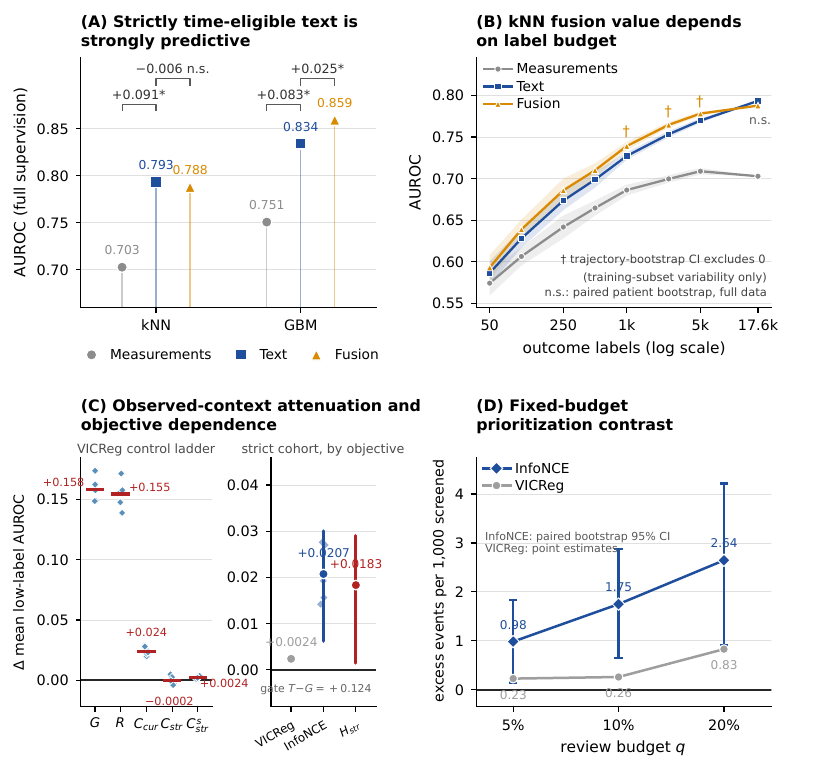}{0.74\linewidth}{3.7in}
\caption{\textbf{Text value, observed-context attenuation, and objective dependence.}
\textbf{(A)} Full-supervision AUROC on the strict-timing cohort. Brackets show paired patient-bootstrap
contrasts; $*$ denotes an interval excluding zero. Gradient-boosting fusion improves on text, whereas kNN
fusion does not. \textbf{(B)} kNN performance across label budgets. Bands and daggers summarize
training-subset variability; the full-supervision comparison instead uses the paired patient bootstrap.
\textbf{(C)} Left: the VICReg control ladder, with $G$ for global shuffling, $R$ for era matching,
$C_{cur}$ for the coarse observed-context control, $C_{str}$ for the strongest control on the
corrected-feature cohort, and $C^{s}_{str}$ for its strict-timing counterpart. Four of five
assignment-level intervals exclude zero for $C_{cur}$. Right: strict-cohort contrasts for VICReg and
InfoNCE, together with the paired objective interaction $H_{str}$. The VICReg estimate is unresolved;
the InfoNCE contrast is positively resolved, while the interaction has a lower bound close to zero.
\textbf{(D)} Excess mortality events detected per $1{,}000$ screened at fixed review budgets under the
strict strong-control comparison. InfoNCE intervals are paired-bootstrap $95\%$ intervals. Diamonds are
assignment means used as controlled sensitivity units. Assignment$\times$seed cells are dependent and
are not treated as independent replicates. These fixed-budget quantities are retrospective
prioritization summaries, not evidence of prospective clinical benefit. Panels A and B are retained
modality and fusion baselines computed under the earlier full-cohort-median preprocessing state and are
shown for contextual characterization only; they enter no pairing-control or objective-interaction
estimand. Panels C and D use the final training-only-imputation pipeline.}
\label{fig:audit}
\end{figure}

\textbf{Estimand and protocol.}
The $C_{\mathrm{strong}}$ comparison is intended to estimate the additional utility of correct note
identity beyond the observed pre-landmark context and coarse documentation burden retained by the
matching procedure. It is not an estimate of the overall value of text. Derangement occurs only during
pretraining; every downstream evaluation pairs a patient with their own measurements and their own note.

Self-supervised optimization uses training-split patients only. Test patients supply no gradients and do
not enter checkpoint selection or hyperparameter choice; they are passed through frozen encoders only for
final evaluation. Measurement-imputation medians and standardization parameters are estimated on training
rows and then applied unchanged to held-out patients. The note basis and downstream head follow the same
training-only rule (Appendix~\ref{sec:arch},~\ref{sec:preproc}).

The corrected-feature audit contains ten assignments $\times$ five seeds; the strict-timing audit contains
five $\times$ five. Because matched assignments overlap, assignment--seed cells are used descriptively
rather than as independent replicates (Appendix~\ref{sec:dependence}). We additionally evaluate three
intermediate controls from the same minimum-cost construction family. These were selected using achieved
matching balance before neural evaluation and provide a check that the conclusion is not tied to one
strong-control specification (Appendix~\ref{sec:frontier}).

In addition to $V_{\mathrm{pair}}(C)$, we report the paired objective interaction
\[
H_{\mathrm{strong}}=
[U(T)-U(C_{\mathrm{strong}})]_{\mathrm{InfoNCE}}-
[U(T)-U(C_{\mathrm{strong}})]_{\mathrm{VICReg}}.
\]
It is recomputed within
each bootstrap replicate using the same patients, labelled subsets, assignments, and matched seeds.
For review fractions $q\in\{0.05,0.10,0.20\}$, patients are ranked by the frozen score and the top
fraction is selected. We summarize sensitivity, PPV, excess events per $1{,}000$ screened, and selected-set
overlap. We omit decision-curve net benefit because the heads use balanced class weights and their scores
are not calibrated probabilities (Appendix~\ref{sec:reviewbudget}).

Four heterogeneity axes on the strict cohort are frozen from training data before subgroup contrasts are
computed. Interactions at a $10\%$ review fraction are assessed with a shared-replicate max-$t$ bootstrap
(Appendix~\ref{sec:heterogeneity}). Secondary analyses reuse the frozen static-summary and
GRU-D~\citep{che2018grud} representations for ICU LOS $>7$ days and hospital LOS $>14$ days. A secondary task is interpreted only
if its $T$-versus-$G$ positive-control gate passes (Appendix~\ref{sec:secondary}).

\section{Results}

\textbf{Text carries the strongest unimodal signal, while fusion gains depend on the estimator and label
regime.} These modality and fusion baselines are retained from the earlier full-cohort-median
preprocessing state, are descriptive context only, and are not used in any corrected pairing-control or
objective-interaction estimand.
On the strict cohort, text exceeds the selected measurements by $+0.090$ AUROC with kNN and $+0.083$
with gradient boosting; both paired patient-bootstrap intervals exclude zero. Performance is nearly the
same before and after imposing strict note timing. Under full supervision, gradient-boosting fusion gains
$+0.0253$ over text ($[+0.0156,+0.0352]$). The corresponding kNN contrast is $-0.0056$
($[-0.0230,+0.0109]$). In the available limited-label kNN trajectories, fusion is better than the
stronger unimodal arm only at $n{=}1000$, $2500$, and $5000$. The full-supervision kNN interval includes
zero, whereas the separately evaluated gradient-boosting interval does not. The trajectory intervals and
the full-data paired-patient intervals therefore quantify different sources of variation.

\textbf{VICReg pairing contrasts shrink as the incorrect-pair control preserves more observed context.}
The true-pair contrast is $+0.158$ against global shuffling and $+0.155$ after era matching. It falls to
$+0.024$ with the coarse observed-context control and to $-0.0002$ ($[-0.0097,+0.0105]$) with
$C_{\mathrm{strong}}$. Under strict timing, the strong-control estimate is $+0.0024$
($[-0.0085,+0.0164]$) (Fig.~\ref{fig:audit}C). The coarse-control pooled contrast remains resolved:
four of five assignment-level intervals exclude zero. None of the ten authoritative strong-control
intervals or the five strict-timing strong-control intervals does. These unresolved estimates should not
be read as equivalence. Within the frozen minimum-cost construction family, the descriptive sequence is
$+0.0637\rightarrow+0.0332\rightarrow+0.0036\rightarrow-0.0002$. It is a within-construction pattern,
not a dose--response analysis and not an equivalence result (Appendix~\ref{sec:frontier}).

\textbf{The strongest-control residual differs between the two frozen alignment objectives.}
For the frozen symmetric InfoNCE specification, the strict-cohort gross-mismatch gate is positive:
$T-G=+0.1234$ ($95\%$ CI $[+0.1057,+0.1388]$), with all five assignment intervals excluding zero.
Against the strong control, strict VICReg gives $+0.0024$ ($[-0.0085,+0.0164]$), whereas strict InfoNCE
gives $+0.0207$ ($[+0.0062,+0.0301]$). Four of five InfoNCE assignment intervals exclude zero. The
paired objective interaction is $+0.0183$ ($[+0.0015,+0.0290]$). On the authoritative cohort, the
InfoNCE replication gives $+0.0237$ ($[+0.0164,+0.0343]$; $10/10$)
(Appendix~\ref{sec:infonce},~\ref{sec:strict}). The direction of the objective interaction is not
invariant to the control. On the authoritative cohort, where both interactions are available on the same
patients, the strong-control interaction is positive ($H_{\mathrm{strong}}=+0.0239$,
$[+0.0093,+0.0346]$) whereas the global-shuffle interaction is negative
($H_{\mathrm{global}}=-0.0218$, $[-0.0482,-0.0016]$); both intervals exclude zero. InfoNCE is therefore
\emph{less} sensitive than VICReg to gross global mismatch while showing the larger residual against the
strong observed-context control. The data provide no support for a control-invariant ordering of the two
objectives, which is the central point of this audit rather than an aside. The contrast is positive at each frozen label budget,
and the pooled estimate remains positive and resolved after leaving out any one budget
(Appendix~\ref{sec:labelbudget}). These observations are limited to the two fixed objectives evaluated
here and do not determine why their behaviour differs.

\textbf{Masking the original counterpart as an explicit negative does not explain the InfoNCE residual.}
In the deranged arms, approximately $5.7\%$ of examples per epoch encounter their original counterpart as
an explicit negative, corresponding to about $23$ such encounters per example over training. Removing
those logits changes the authoritative strong-control contrast by roughly $10^{-5}$
($+0.0237$, $[+0.0164,+0.0343]$) and changes the strict-timing contrast by approximately zero
($+0.0207$). The standard-minus-masked interaction is centred on zero
($[-0.00005,+0.00007]$). This ablation therefore rules out a material contribution from that specific
false-negative mechanism under the evaluated implementation. It does not test other ways in which the
negative set could matter (Appendix~\ref{sec:mask}).

\textbf{The InfoNCE contrast is also visible at fixed retrospective review budgets.}
Relative to $C_{\mathrm{strong}}$, true pairing identifies $0.983$
($95\%$ CI $[+0.148,+1.829]$), $1.749$ ($[+0.641,+2.882]$), and $2.644$
($[+0.904,+4.214]$) additional mortality events per $1{,}000$ screened at $5\%$, $10\%$, and $20\%$
review budgets, respectively (Fig.~\ref{fig:audit}D). The associated sensitivity differences are
$+0.0095$ ($[+0.0014,+0.0177]$), $+0.0169$ ($[+0.0062,+0.0279]$), and $+0.0255$
($[+0.0087,+0.0406]$). Thus the objective-dependent contrast is not restricted to AUROC. Its magnitude
is nevertheless modest, and all review-budget results are retrospective prioritization analyses
(Appendix~\ref{sec:reviewbudget}).

No prespecified heterogeneity interaction is resolved after family-wise correction
(Appendix~\ref{sec:heterogeneity}).

\section{Discussion}
The main result concerns what can be inferred from the negative control, rather than whether pairing
utility is simply present or absent. A global shuffle produces a large true-pair advantage for both
objectives, but this intervention simultaneously breaks several encounter-level similarities. Once the
incorrect note is drawn from a much better matched encounter, the VICReg estimate is unresolved. Under
the frozen symmetric InfoNCE specification, a smaller positive residual remains.

This difference changes the interpretation of a conventional shuffle experiment. Global shuffling is
useful as a gross-mismatch sensitivity check: both pipelines respond strongly when the correspondence
between modalities is heavily disrupted. It is not, however, a specific test of encounter identity. In
the strict InfoNCE analysis, the strong-control residual is about $17\%$ of the global-shuffle contrast,
reported only as a descriptive ratio. The paired interaction between InfoNCE and VICReg remains
positively resolved after the preprocessing correction to training-only imputation, although its lower
confidence bound is close to zero ($+0.01834$, $[+0.00146,+0.02904]$).

The present experiments support a difference between these two frozen objective specifications; they do
not identify the mechanism. Several explanations remain compatible with the results, including differences
in alignment and uniformity geometry~\citep{wang2020alignment}, the hardness and composition of negatives, normalized
temperature-scaled similarity, and the broader distinction between an explicit-negative objective and an
objective without an explicit negative set. The masking experiment narrows this space only slightly. It
shows that active treatment of the original counterpart as an in-batch negative is not materially
responsible for the observed InfoNCE residual under the evaluated ablation. It does not isolate other
negative-set effects, nor does it establish that the residual represents patient-specific semantics.

The fixed-budget analysis gives an operational scale to the statistical contrast. Depending on the review
fraction, the difference corresponds to roughly one to three additional mortality events detected per
$1{,}000$ screened. These are small retrospective prioritization gains. The scores are not
deployment-calibrated probabilities, and the study does not evaluate a prospective workflow,
intervention, or patient outcome. The review-budget results should therefore not be interpreted as
evidence of clinical benefit.

Several limitations bound the claim. InfoNCE is represented by one frozen symmetric specification at one
temperature, batch size, architecture, and downstream head, so the study does not support a general claim
about contrastive learning or CLIP-style systems. The data come from one site, one landmark, and one
primary endpoint, and the analysis is restricted to encounters with an eligible note. The strict
$C_{\mathrm{strong}}$ analysis uses five assignments with overlap $0.7224$. Differences between the
authoritative and strict cohorts cannot be attributed causally to note timing. There is no strict VICReg
global arm and therefore no strict global objective interaction. The prioritization analyses are
retrospective, and the heterogeneity study has limited power for small interactions.

A useful next test is transport rather than further interpretation of the current residual. The same
audit should be repeated across institutions, outcomes, prediction landmarks, and explicit-negative
objectives, with strict prospective availability and context-matched controls retained. Clinically closer
deterioration endpoints would also help determine whether the residual has relevance beyond the mortality
setting studied here.

\paragraph{Conclusion.}
Global shuffling remains a useful check that a multimodal pipeline reacts to severe cross-modal mismatch,
but it provides much stronger evidence than is warranted for encounter-specific measurement--text
pairing. With VICReg, the pairing contrast falls to an unresolved estimate as the incorrect-pair control
preserves more observed pre-landmark context. For the one frozen symmetric InfoNCE specification tested
here, a modest positive residual survives the strongest matching control, strict prospective note timing,
training-only preprocessing, and masking of the original counterpart as an explicit negative. Claims
about patient-specific pairing utility should therefore specify both the negative-control construction and
the alignment objective, because those choices are part of the estimand being tested.

\begin{ack}
Funded by the Deutsche Forschungsgemeinschaft (DFG, German Research Foundation)
-- Project-ID 499552394 -- SFB 1597 (Y. Kord, M. Hess and J. Timmer).
\end{ack}

\newpage
\appendix
\begingroup
\tolerance=1800\relax
\emergencystretch=1.5em
\section{Supplementary material}
Unless explicitly identified as frozen or exploratory, quantities below are from the final training-only-imputation analysis. This compact appendix preserves the audit results needed to interpret the main claims; assignment--seed cells are not treated as independent replicates.

\subsection{Strict prospective note-timing audit}\label{sec:timing}
The original extraction filtered notes by \texttt{CHARTTIME} but did not require prospective \texttt{STORETIME}. Of 64,169 included notes, 5,634 were stored after the 12-hour landmark and 133 were retrospective addenda; 11 notes met both criteria, yielding 5,756 unique removals (8.97\%). The strict rule left 24,887 patients (17,585 train; 7,302 test; 2,595 deaths) and reduced text volume by 14.8\%. TF--IDF and SVD were refitted on strict-training notes only. The corrected-feature cohort has 25,153 patients and is retained for like-for-like comparisons involving the legacy coarse control.

\subsection{Modality and fusion results}\label{sec:modality}
The quantities in this subsection are retained from the earlier full-cohort-median preprocessing state
and were not regenerated under training-only imputation; they are descriptive baselines and enter no
pairing-control or objective-interaction estimand. On the strict cohort, full-supervision AUROC was 0.703/0.793/0.788 for kNN measurement/text/fusion and 0.751/0.834/0.859 for gradient boosting. Paired patient-bootstrap text-minus-measurement contrasts were $+0.0905$ (kNN) and $+0.0831$ (GBM), both excluding zero. Fusion-minus-text was $-0.0056$ $[-0.0230,+0.0109]$ for kNN and $+0.0253$ $[+0.0156,+0.0352]$ for GBM. Limited-label trajectories were computed for kNN only; trajectory-bootstrap intervals exclude zero at $n=1000,2500,5000$, while the full-supervision kNN paired-patient interval includes zero.

\subsection{Observed-context matching, balance and integrity}\label{sec:matching}
Both clinical controls constrain pairs within EHR era, ICU unit, and admission type. Relative to the coarse control, the strong control reduces standardized measurement-summary distance, age difference, completeness difference, and note-length difference while preserving exact one-to-one, self-pair-free assignments. Outcomes, predicted risk, semantic note features, future variables, and post-landmark information are prohibited. The matching representation is frozen before downstream neural evaluation.

\begin{table}[!htbp]
\centering\scriptsize
\caption{Matching balance, mean over assignments, corrected-feature cohort. ``Measurement distance''
is the 11-dimensional standardized measurement-summary distance; ``context distance'' is the
26-dimensional shrinkage-Mahalanobis distance used by the strong matching solver.}
\begin{tabular}{@{}lcccccc@{}}
\toprule
condition & era & unit & age diff. & completeness diff. & meas. dist. & context dist. \\
\midrule
$C_{\mathrm{current}}$ & $0.9999$ & $0.9996$ & $18.34$ & $1.388$ & $2.927$ & $5.821$ \\
$C_{\mathrm{strong}}$ & $0.9999$ & $0.9997$ & $9.91$ & $0.123$ & $1.708$ & $2.544$ \\
$G$ global & $0.6385$ & $0.2282$ & $19.08$ & $1.522$ & $3.430$ & $6.254$ \\
$R$ era-matched & $1.0000$ & $0.2289$ & $19.05$ & $1.518$ & $3.431$ & $6.211$ \\
\bottomrule
\end{tabular}
\end{table}

\subsection{Neural architectures and frozen training specifications}\label{sec:arch}\label{sec:supp_architecture}
The measurement encoder maps 11 static summaries through a two-layer MLP to 32 dimensions; the note encoder maps the 64-dimensional TF--IDF/SVD representation through the matched architecture. VICReg is applied directly to the encoder outputs with coefficients $(25,25,1)$. Adam uses learning rate $10^{-3}$, batch size 1024, 400 fixed epochs, deterministic fp32 CPU execution, and final-epoch checkpoints. The frozen downstream representation concatenates the two 32-dimensional outputs and fits an $L_2$-regularized balanced logistic head separately for each frozen labelled subset and budget. Derangement is confined to pretraining; final evaluation always uses each patient's own note and measurements.

\subsection{Authoritative deterministic rerun}\label{sec:repro}
An initialization-order defect in an earlier implementation made declared seeds depend on prior calls. The corrected runner resets Python, NumPy, and PyTorch RNGs immediately before encoder construction, removes a redundant reinitialization loop, fixes one numerical thread per cell, and executes cells in isolated processes. Architecture, initialization distribution, optimizer, epochs, batch size, objective coefficients, and downstream protocol are unchanged. The authoritative 160-cell VICReg grid completed with zero failures or collapsed runs; 23/23 determinism and integrity tests passed.

\subsection{Explicit temporal-encoder sensitivity}\label{sec:temporal}
A frozen GRU-D sensitivity replaced the 11 static summaries with 12 hourly bins of the same variables while retaining the note encoder, VICReg objective, assignments, labelled subsets, and downstream head. The global-shuffle gate remained large, whereas the strong-control contrast was negative at every label budget and unresolved assignment-wise. This is a specification check, not evidence that mismatching is beneficial.

\begin{table}[!htbp]
\centering\scriptsize
\caption{GRU-D temporal-encoder sensitivity on the corrected-feature cohort. Contrasts are
$U(T)-U(C)$; assignment--seed cells remain controlled sensitivities rather than independent
replicates.}
\begin{tabular}{@{}lccccc@{}}
\toprule
control & contrast & cells $+$ & assignments $+$ & LOAO range & intervals excluding $0$ \\
\midrule
$G$ & $+0.12859$ & $25/25$ & $5/5$ & $[+0.126,+0.131]$ & $5/5$ \\
$C_{\mathrm{strong}}$ & $-0.01187$ & $0/50$ & $0/10$ & $[-0.0122,-0.0114]$ & $0/10$ \\
\bottomrule
\end{tabular}
\end{table}

\subsection{Secondary downstream outcome generalization}\label{sec:secondary}
The frozen static and GRU-D representations were reused for ICU LOS $>7$ days and hospital LOS $>14$ days. All four outcome--representation combinations passed the global-shuffle positive-control gate. Three strong-control contrasts were non-positive; the remaining temporal hospital-LOS contrast was $+0.0035$ but no assignment-level interval excluded zero and the sign changed across label budgets. It remains an unresolved positive hint rather than an established finding.

\begin{table}[!htbp]
\centering\scriptsize
\caption{Secondary resource-utilization outcomes using frozen static-summary and temporal
representations. Contrasts are $U(T)-U(C)$ in mean low-label AUROC. Cells are assignment $\times$
neural-seed runs and are controlled sensitivities, not independent replicates.}
\label{tab:secondary_outcomes}
\begin{tabular}{@{}llrrrrrr@{}}
\toprule
outcome & representation & $\Delta(G)$ & $\Delta(C_{\mathrm{strong}})$ & cells $+$ & assignments $+$ & intervals $\neq0$ & class \\
\midrule
ICU LOS $>7$d & static   & $+0.1520$ & $-0.0017$ & $19/50$ & $3/10$  & $0/10$ & A1 \\
ICU LOS $>7$d & temporal & $+0.1278$ & $-0.0009$ & $24/50$ & $2/10$  & $0/10$ & A1 \\
Hospital LOS $>14$d & static   & $+0.0928$ & $-0.0017$ & $11/50$ & $2/10$  & $0/10$ & A1 \\
Hospital LOS $>14$d & temporal & $+0.0680$ & $+0.0035$ & $41/50$ & $10/10$ & $0/10$ & A2 \\
\bottomrule
\end{tabular}
\end{table}

\begin{figure}[!htbp]
\centering
\compatfigalt{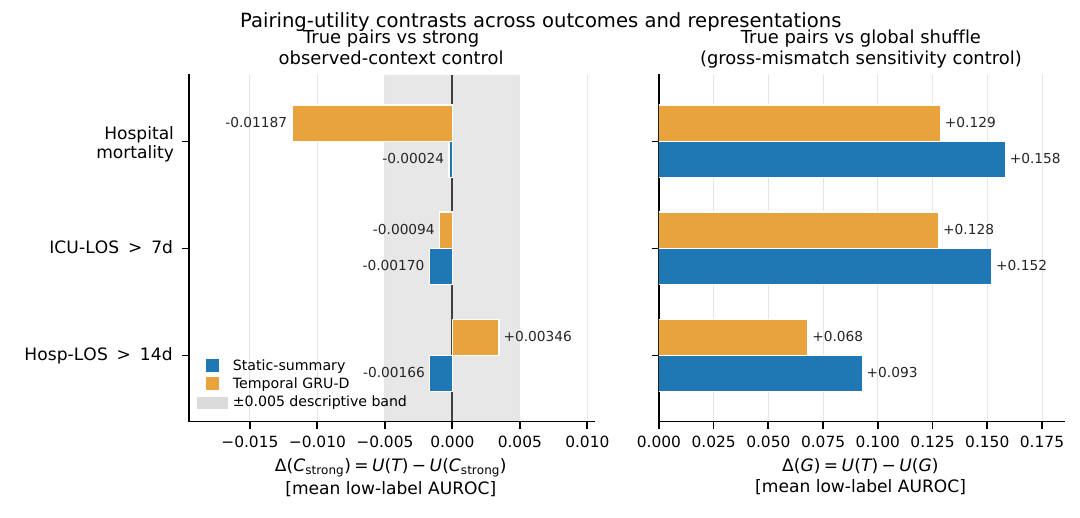}{figures/fig2_pairing_contrasts.png}{0.82\linewidth}{2.4in}
\caption{\textbf{Pairing-utility contrasts across outcomes and representation families.}
Left: true pairing versus the strong observed-context control. All estimates lie within the
prespecified $\pm0.005$ descriptive practical-negligibility band except the negative temporal
mortality estimate; the band is a descriptive negligibility reference, not an equivalence interval.
All static-summary bars derive from the final training-only-imputation
pipeline: the length-of-stay heads were refitted on representations obtained by forward-passing the
corrected checkpoints, using the same frozen labels and prespecified nested subsets. The GRU-D bars are
unchanged because that encoder consumes the hourly time-series tensor rather than the median-imputed
static summary.
Right: true pairing versus global shuffling, a gross-mismatch sensitivity control that
simultaneously destroys EHR era, ICU unit, admission type and physiological similarity; its large
contrast shows sensitivity to gross cross-modal mismatch but does not establish encounter-specific
pairing utility. Bars are descriptive point estimates. No strong-control
assignment-level bootstrap interval excluded zero. Hospital-mortality bars are the authoritative
static-summary and frozen temporal estimates. The two secondary outcomes are related
resource-utilization endpoints.}
\label{fig:secondary_pairing}
\end{figure}

\subsection{Exploratory context--identity factorized alignment probe}\label{sec:cifa}
This outcome-blind exploratory probe asked whether lightweight context and residual heads on the frozen GRU-D backbone could separate broad observed context from encounter-specific residual correspondence. The full model passed six of seven prespecified mechanism gates but missed the held-out strong-control ranking threshold ($0.5982$ versus the required $>0.60$). No collapse or nondeterminism was detected. The correct classification was ARCH0; the downstream CIFA grid was not run and CIFA is not treated as a model contribution.

\begin{table}[!htbp]
\centering\scriptsize
\caption{Outcome-blind CIFA diagnostics on held-out $C_{\mathrm{strong}}$ assignments a5--a9.}
\label{tab:cifa_diagnostics}
\begin{tabular}{@{}lccc@{}}
\toprule
metric & B1 & B2 & B3 \\
\midrule
true-vs-$G$ residual ranking & $0.8454$ & $0.8394$ & $0.8407$ \\
true-vs-$C_{\mathrm{strong}}$ residual ranking & $0.5973$ & $0.5997$ & $0.5982$ \\
positive residual separation & $5/5$ & $5/5$ & $5/5$ \\
residual retrieval@1 & $0.0009$ & $0.0007$ & $0.0016$ \\
residual retrieval@10 & $0.0114$ & $0.0119$ & $0.0130$ \\
context--residual cross-covariance & -- & $110.49$ & $109.93$ \\
collapsed head & no & no & no \\
\bottomrule
\end{tabular}
\end{table}
\begin{table}[!htbp]
\centering\scriptsize
\caption{Prespecified mechanism gate for the full factorized model B3.}
\label{tab:cifa_gate}
\begin{tabular}{@{}lccc@{}}
\toprule
gate & threshold & B3 value & result \\
\midrule
true-vs-$G$ residual ranking & $>0.75$ & $0.8407$ & pass \\
true-vs-$C_{\mathrm{strong}}$ residual ranking & $>0.60$ & $0.5982$ & fail \\
positive residual separation & $\geq4/5$ & $5/5$ & pass \\
no head collapse & all heads & true & pass \\
B3 cross-covariance $<$ B2 & descriptive & $109.93<110.49$ & pass \\
B3 residual separation $\geq$ B1 & descriptive & $5/5\geq5/5$ & pass \\
bitwise determinism & matching hashes & true & pass \\
\bottomrule
\end{tabular}
\end{table}
\begin{figure}[!htbp]
\centering
\compatfigalt{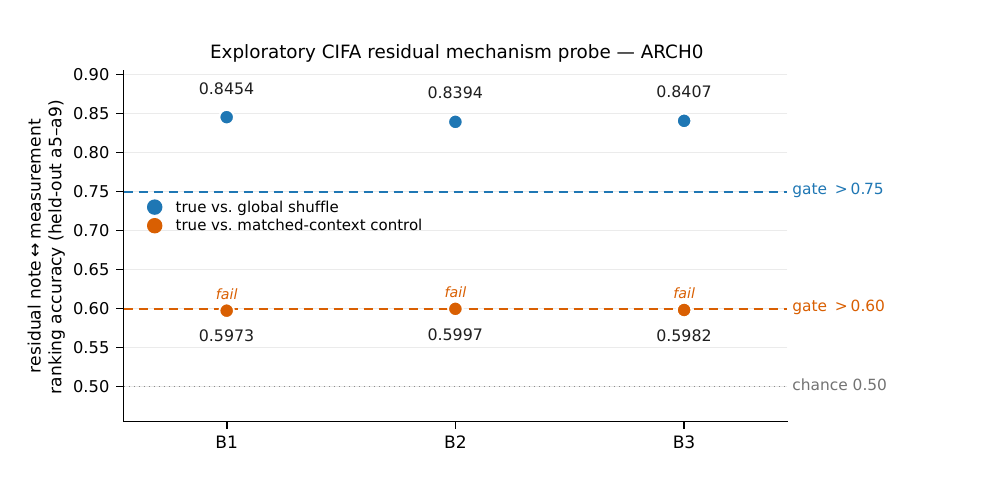}{figures/fig2_cifa_mechanism.png}{0.68\linewidth}{2.2in}
\caption{\textbf{Exploratory CIFA mechanism probe.}
All three variants distinguish true pairs from global shuffles well above the $0.75$ gate, but none
clears the prespecified strong-control gate of $>0.60$ against held-out strong observed-context
matches: B1 $0.5973$, B2 $0.5997$ and B3 $0.5982$ all fail, B2 by $0.0003$. Values are shown to four
decimals because the gate is strictly greater than $0.60$ and three-decimal rounding would render
B2 as $0.600$. Positions are plotted as points rather than bars because the axis is truncated near
chance. B3 is the full factorized model. Because the mechanism gate failed, no downstream
architecture evaluation was performed.}
\label{fig:cifa_mechanism}
\end{figure}

\subsection{Progressive mismatch ladder (VICReg)}\label{sec:ladder}
Contrasts are $V_{\mathrm{pair}}(C)=U(T)-U(C)$ in mean low-label AUROC. Era matching changes little relative to global shuffling; the contrast falls sharply under coarse context preservation and is unresolved under the strongest control. Cross-arm differences are descriptive unless a direct contrast was prespecified.

\begin{table}[!htbp]
\centering\scriptsize
\caption{Full ladder with dispersion. Cells are assignment $\times$ neural-seed runs and are not
independent replicates.}
\begin{tabular}{@{}llccccc@{}}
\toprule
control & cohort & contrast & cell SD & cells $+$ & assignments $+$ & seeds $+$ \\
\midrule
$G$ & corrected & $+0.15823$ & $0.01700$ & $25/25$ & $5/5$ & $5/5$ \\
$R$ & corrected & $+0.15452$ & $0.02068$ & $25/25$ & $5/5$ & $5/5$ \\
$C_{\mathrm{current}}$ & corrected & $+0.02365$ & $0.00825$ & $25/25$ & $5/5$ & $4/5$ \\
$C_{\mathrm{strong}}$ & corrected & $-0.00024$ & $0.00426$ & $24/50$ & $5/10$ & $3/5$ \\
$C_{\mathrm{strong}}$ & strict & $+0.00239$ & $0.00349$ & $17/25$ & $5/5$ & $3/5$ \\
\bottomrule
\end{tabular}
\end{table}

\subsection{Construction-conditioned pairing-utility frontier (VICReg)}\label{sec:frontier}
Three intermediate controls (L1--L3) were selected using achieved matching balance alone and frozen before neural evaluation. Within this single minimum-cost derangement family the estimated contrast declines $+0.06374\rightarrow+0.03317\rightarrow+0.00361\rightarrow-0.00024$. Because block size changes both balance and feasible derangement geometry, this is a construction-conditioned frontier rather than a universal dose--response relation. All 27 frontier cells completed without failure or collapse.

\begin{table}[!htbp]
\centering\scriptsize
\caption{Frozen frontier levels. Cells are assignment $\times$ neural-seed runs and are controlled
sensitivities, not independent replicates.}
\begin{tabular}{@{}llccccc@{}}
\toprule
level & block & mean Mahalanobis & $\Delta_{\mathrm{pair}}$ & cell SD & cells $+$ & assignments $+$ \\
\midrule
L1 & $2$ & $5.3689$ & $+0.06374$ & $0.0048$ & $9/9$ & $3/3$ \\
L2 & $8$ & $4.3552$ & $+0.03317$ & $0.0079$ & $9/9$ & $3/3$ \\
L3 & $64$ & $3.2092$ & $+0.00361$ & $0.0034$ & $7/9$ & $3/3$ \\
\midrule
$C_{\mathrm{strong}}$ & authoritative & $2.5441$ & $-0.00024$ & $0.00426$ & $24/50$ & $5/10$ \\
\bottomrule
\end{tabular}
\end{table}

\begin{figure}[!htbp]
\centering
\compatfig{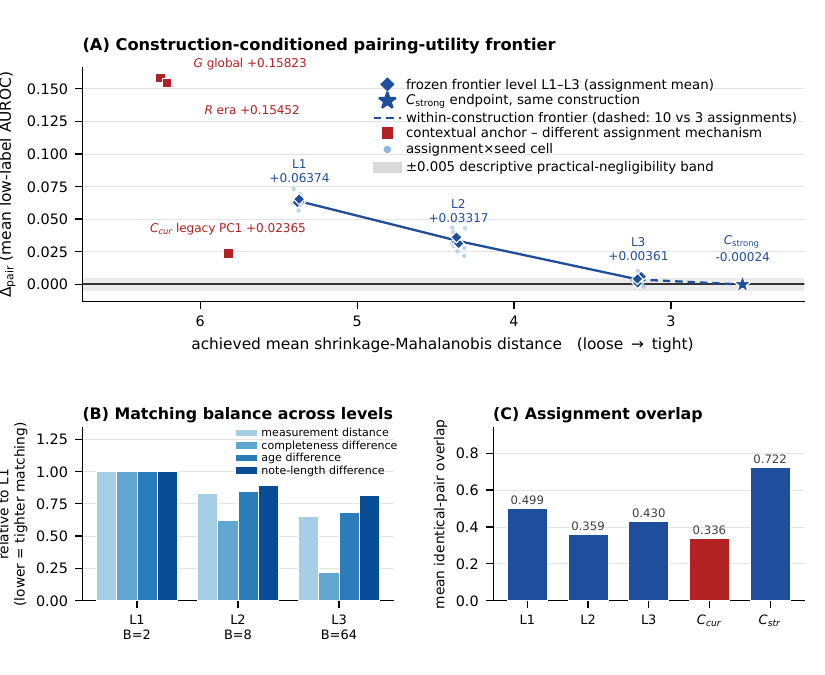}{0.88\linewidth}{3.0in}
\caption{\textbf{Construction-conditioned pairing-utility frontier.}
Estimated downstream pairing utility as observed-context matching tightens. L1--L3 were selected
using achieved balance alone and frozen before neural evaluation within a fixed minimum-cost
derangement construction. Their descriptive contrasts decline monotonically toward the authoritative
$C_{\mathrm{strong}}$ result. Only L1--L3 and $C_{\mathrm{strong}}$ define the within-construction
frontier: all four are solved by the same minimum-cost shrinkage-Mahalanobis derangement family with
block size the only varying parameter, and they alone are joined by the frontier line, drawn dashed
into $C_{\mathrm{strong}}$ because that endpoint uses ten assignments rather than three. $G$, $R$ and
the legacy $C_{\mathrm{current}}$ are contextual anchors generated by different assignment mechanisms
and are deliberately not connected. Because block size changes both achieved balance and feasible
derangement geometry, achieved Mahalanobis distance is not a universal control-strength axis across
mechanisms; $C_{\mathrm{current}}$ accordingly does not lie on the curve, showing that mean balance
alone does not characterize control hardness across constructions. Points show assignment means and
lighter markers assignment--seed cells; these are controlled sensitivities, not independent samples.
The shaded $\pm0.005$ region is a descriptive practical-negligibility band, not an equivalence
interval. Panel B normalizes matching-balance measures relative to L1, where lower values indicate
tighter matching. Panel C reports mean identical-pair overlap ($C_{cur}$ and $C_{str}$ abbreviate
$C_{\mathrm{current}}$ and $C_{\mathrm{strong}}$).}
\label{fig:frontier}
\end{figure}

\subsection{VICReg assignment-level and bootstrap analyses}\label{sec:bootstrap}
Patient-level paired bootstraps jointly resample patients across arms, sample the labelled-subset index within each replicate, average matched seeds, and form paired contrasts. Assignments overlap and are reported as controlled sensitivity units. Under the strongest control, neither the authoritative nor strict VICReg assignment-level family resolves a positive residual. Budget-specific estimates are also reported without treating budgets as independent studies.

\begin{table}[!htbp]
\centering\scriptsize
\caption{Corrected seed-averaged paired patient bootstrap, summarized at the assignment level. The
interval-range column gives the smallest lower to the largest upper assignment-level 95\% bound; it is not
a pooled confidence interval.}
\begin{tabular}{@{}llcccc@{}}
\toprule
control & cohort & descriptive & boot. centre & 95\% range & intervals excl. $0$ \\
\midrule
$C_{\mathrm{current}}$ & corrected & $+0.02365$ & $+0.02365$ & $[+0.00775,+0.04056]$ & $4/5$ \\
$C_{\mathrm{strong}}$ & corrected & $-0.00024$ & $-0.00024$ & $[-0.00965,+0.01048]$ & $0/10$ \\
$C_{\mathrm{strong}}$ & strict & $+0.00239$ & $+0.00239$ & $[-0.00848,+0.01638]$ & $0/5$ \\
\bottomrule
\end{tabular}
\end{table}

\begin{table}[!htbp]
\centering\scriptsize
\caption{Budget-specific static-summary $T-C_{\mathrm{strong}}$ contrasts on the corrected-feature cohort.
Assignments and cells are positive when the corresponding contrast exceeds zero.}
\begin{tabular}{@{}rccc@{}}
\toprule
label budget & contrast & positive assignments & positive assignment--seed cells \\
\midrule
$50$ & $+0.00345$ & $7/10$ & $31/50$ \\
$100$ & $-0.01094$ & $0/10$ & $7/50$ \\
$250$ & $-0.00108$ & $3/10$ & $21/50$ \\
$500$ & $+0.00246$ & $9/10$ & $36/50$ \\
$1000$ & $+0.00491$ & $10/10$ & $44/50$ \\
\bottomrule
\end{tabular}
\end{table}

\subsection{Exploratory direct comparison of frozen control ensembles}\label{sec:directcontrol}
A post-hoc direct comparison of the coarse and strong VICReg controls was computed only after both frozen arm-specific results were available. The corrected difference is approximately $+0.02389$ and is statistically resolved under the paired analysis. It is reported as an exploratory comparison of two specific control constructions, not as a causal effect of ``matching strength.

\subsection{Frozen BiomedBERT representation sensitivity}\label{sec:biomedbert_sensitivity}
A strict-cohort sensitivity replaced TF--IDF/SVD notes with local BiomedBERT embeddings---the checkpoint introduced as PubMedBERT by \citet{gu2021biomedbert}---reduced to 64 dimensions by training-only PCA. The global-shuffle gate is $+0.14229$ $[+0.12824,+0.16127]$ with 5/5 intervals excluding zero. The strong-control VICReg contrast is $+0.00709$ $[-0.00200,+0.01630]$ with 0/5 intervals excluding zero; its paired interaction against TF--IDF/SVD is $+0.00471$ $[-0.01619,+0.01893]$. No resolved representation interaction is established.

\begin{table}[!htbp]
\centering\scriptsize
\caption{Frozen BiomedBERT representation sensitivity, strict cohort. The first two rows are
within-representation pairing contrasts; $H_S$ is the paired difference between the BiomedBERT and
TF--IDF/SVD strong-control contrasts, formed inside each bootstrap replicate. Intervals are two-sided
$95\%$ percentile intervals from the corrected seed-averaged paired patient--subset bootstrap.
Assignment--seed cells are not independent replicates. No row is an equivalence test.}
\begin{tabular}{@{}lccc@{}}
\toprule
quantity & estimate & 95\% interval & assignment intervals excluding zero \\
\midrule
BiomedBERT $T-G_{\mathrm{strict}}$ & $+0.14229$ & $[+0.12824,+0.16127]$ & $5/5$ \\
BiomedBERT $T-C_{\mathrm{strong,strict}}$ & $+0.00709$ & $[-0.00200,+0.01630]$ & $0/5$ \\
interaction $H_S$ & $+0.00471$ & $[-0.01619,+0.01893]$ & $0/5$ \\
\bottomrule
\end{tabular}
\end{table}

\subsection{Representation diagnostics with uncertainty}\label{sec:repr}
Retrieval and physiology probes are representation diagnostics rather than clinical-utility measures. True pairing improves retrieval over random chance, while strong matching retains substantial above-chance retrieval. These diagnostics are not used to reinterpret unresolved downstream pairing contrasts and do not establish patient-specific semantics.

\subsection{Claim limitations and assignment dependence}\label{sec:dependence}
Assignments share patients and often share candidate notes; seeds within an assignment share that assignment. Assignment$\times$seed cells are therefore not independent replicates. Patient-level paired bootstrap intervals support the principal estimates, while assignment-level intervals, seed summaries, and leave-one-assignment-out ranges probe sensitivity to the finite assignment set. Unresolved intervals are not interpreted as equivalence.

\subsection{Endpoint and feature integrity}\label{sec:integrity}
The mortality endpoint is admission-level \texttt{HOSPITAL\_EXPIRE\_FLAG}. Structured features are limited to the frozen first-12-hour panel; matching uses pre-landmark context only. Future outcomes, discharge information, predicted risks, lexical note similarity, and post-landmark measurements are excluded from control construction. Patient-disjoint train/test membership is preserved throughout.

\subsection{Fixed-review-budget utility}\label{sec:reviewbudget}
At review fraction $q$, the top $\lceil qN\rceil$ patients are selected by the frozen score. Balanced class weights mean the score is not interpreted as a calibrated probability; decision-curve net benefit is not reported. The fixed-budget quantities are retrospective prioritization summaries.

\begin{table}[!htbp]\centering\scriptsize
\caption{VICReg excess events detected per $1{,}000$ screened, $T$ minus control, pooled
($2{,}000$ replicates).}
\begin{tabular}{@{}llcccc@{}}\toprule
cohort & control & $q$ & estimate & $95\%$ CI & excludes $0$ \\\midrule
authoritative & G & $0.05$ & $+9.431$ & $[+7.616,+11.365]$ & yes \\
authoritative & G & $0.10$ & $+13.716$ & $[+11.575,+16.089]$ & yes \\
authoritative & G & $0.20$ & $+19.159$ & $[+16.702,+22.042]$ & yes \\
authoritative & C\_current & $0.05$ & $+0.274$ & $[-1.450,+2.161]$ & no \\
authoritative & C\_current & $0.10$ & $+0.317$ & $[-1.692,+2.478]$ & no \\
authoritative & C\_current & $0.20$ & $+2.041$ & $[-0.208,+4.419]$ & no \\
authoritative & C\_strong & $0.05$ & $-0.022$ & $[-1.059,+0.950]$ & no \\
authoritative & C\_strong & $0.10$ & $-0.203$ & $[-1.497,+0.982]$ & no \\
authoritative & C\_strong & $0.20$ & $+0.042$ & $[-1.445,+1.456]$ & no \\
strict & C\_strong & $0.05$ & $+0.227$ & $[-0.779,+1.195]$ & no \\
strict & C\_strong & $0.10$ & $+0.260$ & $[-1.382,+1.902]$ & no \\
strict & C\_strong & $0.20$ & $+0.829$ & $[-0.959,+2.747]$ & no \\
\bottomrule\end{tabular}\end{table}

\subsection{Prespecified clinical heterogeneity}\label{sec:heterogeneity}
Four training-frozen axes were tested on the strict cohort: physiological missingness, documentation burden, ICU category, and EHR era. At the $10\%$ within-slice review budget, all subgroups met prespecified adequacy thresholds. No interaction was resolved on either primary metric after max-$t$ family-wise correction. The largest excess-events interaction was surgical ICU at $+0.81$ per 1,000 screened $[-0.66,+2.14]$. A nominal AUROC missingness interaction failed the family-wise critical value and is hypothesis-generating only.

\subsection{Frozen symmetric InfoNCE objective sensitivity}\label{sec:infonce}
The objective-sensitivity grid keeps cohort, representation, assignments, seeds, labelled subsets, architecture, optimizer, downstream head, and evaluation protocol fixed; only the alignment objective changes. On the authoritative cohort, the InfoNCE $T-G$ positive control is large and the $T-C_{\mathrm{strong}}$ contrast is approximately $+0.02368$, with all ten assignment-level intervals excluding zero. On this cohort both objective interactions are defined on the same patients, and they have opposite signs: $H_{\mathrm{strong}}=+0.02392$ $[+0.00934,+0.03456]$ against the strong observed-context control, and $H_{\mathrm{global}}=-0.02184$ $[-0.04820,-0.00162]$ against the global shuffle, with the authoritative InfoNCE $T-G$ contrast at $+0.13639$. Both intervals exclude zero, so neither objective is uniformly more sensitive to mismatch; which objective appears more sensitive depends on the negative control used. This corroborates, but does not replace, the strict objective comparison.

\subsection{Original-counterpart negative-masking ablation}\label{sec:mask}
When a deranged example's original counterpart appears in the batch, that one non-positive logit is masked from both symmetric InfoNCE denominators; the assigned positive and every other negative remain. The true arm is a verified no-op. Eligible exposure is about $5.7\%$ of examples per epoch, or about 22.7 exposures per patient over 400 epochs. The standard-minus-masked interaction is essentially zero, so this specific false-negative mechanism does not materially explain the residual.

\subsection{Strict prospective-timing objective replication}\label{sec:strict}
The strict cohort repeats the strongest-control objective comparison under prospectively available notes. VICReg remains unresolved, whereas one frozen symmetric InfoNCE specification retains a modest positive residual. The paired objective interaction is resolved but has a lower confidence bound close to zero.

\begin{table}[!ht]\centering\scriptsize
\caption{Strict-cohort InfoNCE $T-C_{\mathrm{strong}}$ by assignment (mean low-label AUROC).
Entries are the bootstrap mean and two-sided $95\%$ percentile interval over the $20{,}000$ replicates of
the corrected training-only-imputation analysis, aggregated exactly as for the pooled estimate. The same
aggregation reproduces the pooled strict contrast, its interval, and the $4/5$ count without discrepancy.
Assignments are controlled sensitivity units and are not independent replicates.}
\begin{tabular}{@{}lccc@{}}\toprule
assignment & bootstrap mean & $95\%$ CI & excludes $0$ \\\midrule
a0 & $+0.01904$ & $[+0.00366,+0.03045]$ & yes \\
a1 & $+0.02187$ & $[+0.01054,+0.03277]$ & yes \\
a2 & $+0.02123$ & $[-0.00079,+0.03632]$ & no \\
a3 & $+0.01903$ & $[+0.00871,+0.03099]$ & yes \\
a4 & $+0.02239$ & $[+0.00590,+0.03268]$ & yes \\
\bottomrule\end{tabular}\end{table}

\begin{table}[H]\centering\scriptsize
\caption{Strict-cohort fixed-review-budget contrasts, $T$ minus $C_{\mathrm{strong}}$, under the frozen
symmetric InfoNCE specification. Paired bootstrap, $20{,}000$ replicates, from the frozen strict-cohort
predictions; patients resampled jointly across arms, labelled-subset index sampled with them, matched
seeds averaged within each replicate, assignments treated as controlled sensitivity units.}
\begin{tabular}{@{}lccc@{}}\toprule
$q$ & $\Delta$ sensitivity & $\Delta$ PPV & excess events / $1{,}000$ \\\midrule
$ 0.05$ & $+0.0095$ $[+0.0014,+0.0177]$ & $+0.0196$ $[+0.0030,+0.0365]$ & $+0.983$ $[+0.148,+1.829]$ \\
$ 0.10$ & $+0.0169$ $[+0.0062,+0.0279]$ & $+0.0175$ $[+0.0064,+0.0288]$ & $+1.749$ $[+0.641,+2.882]$ \\
$ 0.20$ & $+0.0255$ $[+0.0087,+0.0406]$ & $+0.0132$ $[+0.0045,+0.0211]$ & $+2.644$ $[+0.904,+4.214]$ \\
\bottomrule\end{tabular}\end{table}

\subsection{Preprocessing provenance and a corrected implementation}\label{sec:preproc}
An implementation audit found that an earlier analysis state estimated measurement-imputation medians from the full cohort. The final analysis estimates all imputation medians and standardization statistics from training patients only. The correction was material at the feature level (e.g., a 0.2853 post-imputation training-SD shift for CRP on the corrected-feature cohort) and therefore triggered regeneration of every affected retained analysis: 617 neural cells, zero failures. The central conclusions were unchanged. The only changed inferential detail is that the pooled $C_{\mathrm{current}}$ contrast remains resolved but four, rather than five, assignment-level intervals exclude zero.

\subsection{Label-budget decomposition of the strict InfoNCE residual}\label{sec:labelbudget}
This secondary decomposition was frozen after the pooled strict InfoNCE result was known but before budget-specific contrasts were inspected. All five point estimates are positive. The conservative max-$t$ family does not resolve every individual budget, so the paper does not claim ``resolution at every budget.'' The pooled estimate remains positive and resolved after leaving out any one budget.

\begin{table}[!ht]\centering\scriptsize
\caption{Strict-cohort $T-C_{\mathrm{strong}}$ by label budget under the frozen symmetric InfoNCE
specification, with the strict VICReg comparator and the paired objective interaction
$H(n)$ formed inside each replicate. Budgets are components of one pooled estimand, not independent
replications: they share test patients, assignments and neural seeds.}
\begin{tabular}{@{}lccccc@{}}\toprule
$n$ & $\Delta$ InfoNCE & pointwise $95\%$ & simultaneous $95\%$ & assign.\ $+$ & VICReg $\Delta$ \quad $H(n)$ \\\midrule
$50$    & $+0.0276$ & $[+0.0074,+0.0504]$ & $[-0.0023,+0.0575]$ & $5/5$ & $-0.0016$ \quad $+0.0293$ \\
$100$   & $+0.0270$ & $[+0.0017,+0.0539]$ & $[-0.0103,+0.0643]$ & $5/5$ & $-0.0027$ \quad $+0.0297$ \\
$250$   & $+0.0192$ & $[-0.0002,+0.0356]$ & $[-0.0024,+0.0409]$ & $5/5$ & $+0.0020$ \quad $+0.0173$ \\
$500$   & $+0.0156$ & $[-0.0022,+0.0347]$ & $[-0.0076,+0.0388]$ & $5/5$ & $+0.0056$ \quad $+0.0100$ \\
$1000$  & $+0.0142$ & $[+0.0063,+0.0270]$ & $[+0.0020,+0.0264]$ & $5/5$ & $+0.0087$ \quad $+0.0055$ \\
\bottomrule\end{tabular}\end{table}

\begin{table}[!ht]\centering\scriptsize
\caption{Leave-one-budget-out pooled strict InfoNCE $T-C_{\mathrm{strong}}$ contrasts. Not
cross-validation and not independent replication.}
\begin{tabular}{@{}lccc@{}}\toprule
budget omitted & pooled $\Delta$ & $95\%$ CI & shift from $+0.02074$ \\\midrule
$50$    & $+0.01902$ & $[+0.00358,+0.02733]$ & $-0.00172$ \\
$100$   & $+0.01917$ & $[+0.00670,+0.03027]$ & $-0.00156$ \\
$250$   & $+0.02111$ & $[+0.00773,+0.03226]$ & $+0.00037$ \\
$500$   & $+0.02201$ & $[+0.00776,+0.03120]$ & $+0.00128$ \\
$1000$  & $+0.02237$ & $[+0.00524,+0.03332]$ & $+0.00163$ \\
\bottomrule\end{tabular}\end{table}

\subsection*{Claim boundaries}
The evidence supports large sensitivity to global mismatch; strong attenuation of the VICReg contrast as measured context is preserved; a modest, positively resolved strongest-control residual under one frozen symmetric InfoNCE specification; a resolved paired interaction between the two fixed objectives; and negligible change under the evaluated original-counterpart masking ablation. It does not establish equivalence of the unresolved VICReg residual to zero, general superiority of InfoNCE or contrastive learning, identification of patient-specific semantics, external validity, a causal timing effect, or prospective clinical benefit. The strongest control conditions on measured context and does not eliminate unmeasured confounding.
\endgroup
\end{document}